%% file: mainsinglecolumn.tex
\documentclass{article}
\usepackage{graphicx} 
\usepackage[margin=1in]{geometry}
\usepackage{amsmath,amsthm,amsfonts,amssymb,mathtools}
\usepackage[linesnumbered,ruled,vlined]{algorithm2e}
\usepackage{tikz}
\usepackage{booktabs}
\usepackage{float}
\usepackage{pgfplots}
\usepackage{enumitem}
\pgfplotsset{compat=1.7}
\usetikzlibrary{arrows.meta,positioning}
\usepackage{esvect} 
\usepackage[colorlinks,linkcolor=blue]{hyperref}
\usepackage[capitalise]{cleveref}

\input{macros}
\providecommand{\Description}[1]{}

\theoremstyle{definition}
\newtheorem{definition}{Definition}[section]

\theoremstyle{plain}
\newtheorem{theorem}[definition]{Theorem}

\newtheorem{lemma}[definition]{Lemma}

\newcommand{\email}[1]{\href{mailto:#1}{\texttt{#1}}}

\title{Pseudodeterministic Approximation of Frequency Moments Requires Linear Space}

\date{November 2026}

\begin{document}
\author{
    Michael Chen\\
    Iowa State University\\
    \email{mqychen@iastate.edu}
    \and
    Sourav Chakraborty\\
    Indian Statistical Institute, Kolkata\\
    \email{sourav@isical.ac.in}
    \and
    A. Pavan\\
    Iowa State University\\
    \email{pavan@iastate.edu}
    \and
    N. V. Vinodchandran\\
    University of Nebraska-Lincoln\\
    \email{vinod@unl.edu}
}
\maketitle
\input{Abstract}

\input{content}

\end{document}

%% file: macros.tex
\newcommand{\row}{{\textup{row}}}
\newcommand{\col}{{\textup{col}}}

\DeclareRobustCommand{\Rarrow}{\vv{\mathbf{R}}}
\DeclareRobustCommand{\PDarrow}{\vv{\mathbf{PD}}}

\DeclareMathOperator{\Unif}{\textup{Unif}}
\DeclareMathOperator{\Bern}{\textup{Bern}}

\DeclareMathOperator{\LDim}{{\textup{LDim}}}
\DeclareMathOperator{\dist}{{\textup{dist}}}
\DeclareMathOperator{\dom}{{\textup{dom}}}

\DeclareMathOperator{\GapHam}{\textnormal{\textsc{GapHam}}}

\newcommand{\calA}{{\mathcal{A}}}

\newcommand{\calD}{{\mathcal{D}}}

\newcommand{\calH}{{\mathcal{H}}}

\newcommand{\calP}{{\mathcal{P}}}

\newcommand{\sfF}{{\mathsf{F}}}

\newtheorem*{theoremstar}{Theorem}

%% file: Abstract.tex
\begin{abstract}

We prove that every total completion of Gap Hamming with a fixed linear gap requires $\Omega(n)$ bits of randomized one-way communication. As a consequence, for every fixed $p\in\{0,2,3,\ldots\}$, any one-pass pseudodeterministic streaming algorithm that estimates $p$th frequency moment to within $1/4$ relative error requires $\Omega(n)$ bits of space. This lower bound holds even for insertion-only streams of length at most $n$ over a universe of size $n$ in which each item appears at most twice. For streams of this length, a deterministic algorithm can store the entire frequency vector in
$O(n)$ bits. Thus, for the frequency moment problem, pseudodeterministic approximation requires asymptotically as much space as deterministic exact computation.
\end{abstract}

%% file: content.tex
\input{intro}
\input{Preliminaries}

\input{Contributions}
\input{LowerBound}

\input{ApplicationsOfLowerBound}

\input{Conclusion}
\input{ai}

\bibliographystyle{acm}
\bibliography{bibliography}

%% file: intro.tex
\section{Introduction}
A randomized algorithm $\calA$ is pseudodeterministic if, for every input $x$, there is a canonical output $c_x$ such that $\Pr[\calA(x)=c_x]\geq 3/4$. Gat and Goldwasser introduced this notion to address the issue of reproducibility in randomized computation, where in general independent runs on the same input may yield different valid answers~\cite{GG2011}. In this paper, we study the space complexity of pseudodeterministic algorithms for estimating the $p$th frequency moment $\sfF_p$ in the one-pass insertion-only streaming model. Can pseudodeterministic algorithms estimate $\sfF_p$ in space comparable to that of the best randomized algorithms, or does requiring a canonical estimate bring the space complexity closer to the deterministic bound? Consider $\sfF_0$, the number of distinct elements in a stream over $[n]$. Estimating $\sfF_0$ to within $10\%$ relative error requires $\Omega(n)$ bits of space deterministically~\cite{AMS99}, whereas a randomized algorithm achieves the same accuracy with probability at least $2/3$ using only $O(\log n)$ bits~\cite{BJKST02}. What is the space complexity of estimating $\sfF_0$ pseudodeterministically? Since the work of Goldwasser, Grossman, Mohanty, and Woodruff, who initiated the study of pseudodeterministic streaming algorithms~\cite{GGMW20}, the precise space complexity of pseudodeterministically estimating the $p$th frequency moment $\sfF_p$ has remained open. We settle this question by establishing the following result. 

\begin{theoremstar}
For every integer $p\in\{0,2,3,\ldots\}$, any one-pass pseudodeterministic algorithm that estimates $\sfF_p$ to within $1/4$ relative error requires $\Omega(n)$ bits of space, in the insertion-only streaming model.
\end{theoremstar} 

The lower bound holds even when
each element occurs at most twice in the stream. The bound is asymptotically tight since a deterministic algorithm can store the entire frequency vector of a stream of length at most $O(n)$ in $O(n)$ bits and hence even compute the frequency moments exactly in $O(n)$ space. 

Our streaming lower bound follows via a reduction from one-way communication lower bound for the Gap Hamming problem. Alice receives $x\in\{0,1\}^n$, and Bob receives $y\in\{0,1\}^n$.
Alice sends a single message to Bob. For a fixed $0<\gamma<1/2$, Bob
must output $0$ if the Hamming distance between $x$ and $y$ is at most
$\gamma n$, and $1$ if it is at least $(1-\gamma)n$. For instances which are outside the promise, Bob may output either bit. For this promise version, a randomized one-way protocol uses only $O_\gamma(1)$ bits by comparing the strings at a few publicly chosen random coordinates. 

In the \emph{pseudodeterministic} version of this problem, for every input
pair $(x,y)$ there is a fixed bit $f(x,y)$ that Bob outputs with probability
greater than $2/3$. When the promise is met, $f(x,y)$ must be the correct
answer. When the Hamming distance lies strictly between $\gamma n$ and
$(1-\gamma)n$, either bit may serve as $f(x,y)$, but the choice is fixed
for that pair. Thus $f$ is a \emph{total completion} of Gap Hamming, that
is, a Boolean function defined on all input pairs that agrees with Gap
Hamming on every pair satisfying the promise. What is the randomized one-way communication complexity of a total
completion of Gap Hamming? We show that every completion requires
linear communication.

\begin{theoremstar}
Fix $0<\gamma<1/2$, and let $f$ be any total completion of Gap Hamming
on $n$-bit strings with thresholds $\gamma n$ and $(1-\gamma)n$.
Any randomized one-way protocol that computes $f$ with error at most
$1/3$ on every input pair requires $\Omega(n)$ bits of communication
in the worst case, even with public randomness.
\end{theoremstar}

This bound is asymptotically tight, since Alice can send her entire string to Bob, and is of independent interest beyond its application to streaming.

We prove the above theorem using a result of Feldman
and Xiao~\cite{FX14}. They showed that the randomized one-way communication
complexity of a Boolean function $f$ is at least a constant times the
{\em Littlestone dimension} of its row hypothesis class $\{f(x,\cdot):x\in\{0,1\}^n\}$.
We show that the Littlestone dimension is $\Omega_\gamma(n)$ for every total completion
of Gap Hamming. This  improves the earlier $\Omega(\sqrt{\log n})$ bound
of~\cite{BHHLT26}. The proof proceeds by contradiction. In each round, we
pass to a submatrix in which most entries are $1$ and then fix a 
coordinate on which all remaining row and column strings agree. We use
the drop in Littlestone dimension to bound the loss in the size of the
submatrix. If the initial dimension were too small, a $1$-entry would
survive even after at most $\gamma n$ coordinates remained unfixed. At
that point every remaining pair has Hamming distance at most $\gamma n$,
so the promise forces every entry to be $0$.

\subsection*{Related Work}

\paragraph{Streaming algorithms.}
Since the seminal work of Alon, Matias, and Szegedy~\cite{AMS99}, frequency
moment estimation has been a central problem in streaming algorithms, with
tight space bounds known for several
moments~\cite{BJKST02,Woo04,IW05,KNW10,Bla19,BZ25}. \emph{Pseudodeterministic} streaming algorithms were first studied by
Goldwasser, Grossman, Mohanty, and Woodruff~\cite{GGMW20}. Although these
algorithms capture a natural notion of reproducibility, their space
complexity is not well understood except in limited scenarios. One notable example
is approximate counting, where the goal is to estimate the length of a
stream, which is
$\sfF_1$ in the insertion-only model. For a stream of length $m$, the well-known randomized counter due to Morris~\cite{Morris78} approximates the length of the stream using $O(\log\log m)$ bits. Goldwasser, Grossman, Mohanty, and Woodruff~\cite{GGMW20} asked whether a
pseudodeterministic counter could achieve the same space bound. Braverman,
Krauthgamer, Krishnan, and Sapir~\cite{BKKS23} proved an
$\Omega(\sqrt{\log m/\log\log m})$ lower bound. Grossman, Gupta, and
Sellke~\cite{GGS23} subsequently proved a tight $\Omega(\log m)$ lower
bound, matching the space needed to count exactly.

For the second frequency moment, Goldwasser, Grossman, Mohanty, and
Woodruff~\cite{GGMW20} showed that a pseudodeterministic linear sketch
needs $\Omega(n)$ rows to estimate $\|f\|_2=\sqrt{\sfF_2}$ with high
probability. They left open whether a general pseudodeterministic streaming
algorithm could estimate this norm in polylogarithmic space in the
turnstile model. Our work answers their question even for insertion-only streams. In a recent work, Chen, Chakraborty, Pavan, and Vinodchandran~\cite{CCPV25} studied pseudodeterministic algorithms for
estimating $\sfF_0$ in the insertion-only model. They considered \emph{representation-oblivious} algorithms,
which give the same output distribution on any two streams with the same set
of distinct elements. They proved that every such algorithm requires
$\Omega(n)$ bits in one pass and $\Omega(n/t)$ bits in $t$ passes. 

\paragraph{Communication complexity.}
The communication complexity of total completions of promise problems has received attention recently. In the traditional case, 
Chakrabarti and Regev~\cite{CR12} proved that Gap Hamming with thresholds
$n/2-\sqrt n$ and $n/2+\sqrt n$ requires $\Omega(n)$ bits of randomized
communication, even for 2-way protocols. For our application to streaming, we consider thresholds
$\gamma n$ and $(1-\gamma)n$ for a fixed $0<\gamma<1/2$. Under this
promise, there is a simple public-coin protocol that uses only $O_\gamma(1)$ bits. Fang, G\"o\"os, Harms, and Hatami~\cite{FGHH25} asked whether some total completion of Gap Hamming also
has a constant-cost protocol. Blondal, Hamed Hatami, Pooya Hatami, Lalov, and Tretiak~\cite{BHHLT26} showed that
every completion requires $\Omega(\log\log n)$ bits. They also proved that
the rows of every completion form a class of Littlestone dimension
$\Omega(\sqrt{\log n})$.

G\"o\"os, Harms, Riazanov, Sofronova, Sokolov, and Yuan~\cite{GHRSSY26} gave a partial function for which
randomized and pseudodeterministic communication differ exponentially.
They conjectured that for Gap Hamming every total completion requires
$\Omega(n)$ bits of randomized communication. Very recently, Dahiya, G\"o\"os, Harms, Hamed Hatami, Pooya Hatami, Lovett, and Yuan~\cite{DGHHLHY26} proved an $\Omega_\gamma(n^{2/3})$ lower bound for
every fixed $0<\gamma<1/2$, even for two-way protocols.

We settle the conjectured $\Omega(n)$ bound for one-way protocols. For every
completion $f$, we show that the class of rows
$\{f(x,\cdot):x\in\{0,1\}^n\}$ has Littlestone dimension
$\Theta_\gamma(n)$. By a result of Feldman and Xiao~\cite{FX14}, this
implies that Alice must send $\Omega_\gamma(n)$ bits to Bob. Whether
$o(n)$ bits suffice when Alice and Bob can exchange several messages
remains open.

\subsection*{Organization}
The rest of the paper is organized as follows. In
Section~\ref{sec:preliminaries}, we give the necessary definitions and
preliminaries. In Section~\ref{sec:contributions}, we state our main
results. In Section~\ref{sec:littlestone}, we prove our main theorem on
the Littlestone dimension of the row class of every total completion of
Gap Hamming. In Section~\ref{sec:pseudodeterminism}, we apply this theorem
to prove space lower bounds for pseudodeterministic frequency-moment
estimation. Section~\ref{sec:conclusions} gives our conclusions, and
Section~\ref{sec:ai-statement} states the use of AI in this work.

%% file: Preliminaries.tex
\section{Preliminaries}\label{sec:preliminaries}
\subsection{Hamming Distance}
\begin{definition}[Hamming Distance]
The Hamming distance between two strings $x=x_1\ldots x_n,y=y_1\ldots y_n\in\{0,1\}^n$ is 
\[\dist(x,y)=|\{i\in[n]\mid x_i\neq y_i\}|\]
\end{definition}

\begin{definition}
Let $I\subseteq[n]$ be a set of coordinates.

\begin{enumerate}
\item Two strings $x=x_1\ldots x_n,y=y_1\ldots y_n\in\{0,1\}^n$ agree on $I$ if $\forall i\in I\ldotp x_i=y_i$
\item A rectangle $R\subseteq\{0,1\}^n\times\{0,1\}^n$ agrees on $I$ if for all $(x,y)\in R$, it holds that $x$ and $y$ agree on $I$.
\end{enumerate}
\end{definition}
So if $R$ agrees on $I$ then for any $(x,y)\in R$ disagreements can only occur on $[n]\setminus I$, in particular, for all $(x,y)\in R$ the Hamming distance between them is bounded by $\dist(x,y)\leq n-|I|$.

\begin{definition}[Rectangle bit restriction]
Let $R=A\times B\subseteq\{0,1\}^n\times\{0,1\}^n$ be a rectangle, $i\in[n]$ be an index and $b\in\{0,1\}$. The $(i,b)$-restriction of $R$, is the rectangle $R_{i,b}\subseteq R$ defined as
\[R_{i,b}=\{x\in A:x_i=b\}\times\{y\in B:y_i=b\}\]
\end{definition}
By construction we have that $R_{i,b}$ agrees on $\{i\}$. In particular if $R$ agrees on $I$ then $R_{i,b}$ agrees on $I\cup\{i\}$.

\subsection{Littlestone Dimension}
\begin{definition}[Littlestone dimension \cite{Littlestone1987}]
Let $Y$ be a domain and $\calH\subseteq \{0,1\}^Y$ a class of functions. A mistake tree $T$ over $Y$ and $\calH$ is a binary tree in which each internal node is labeled by a point $y_v\in Y$, and each leaf $\ell$ is labeled by a concept $f_\ell\in \calH$. A mistake tree need not necessarily include all concepts from $\calH$ in its leaves. For every leaf  $\ell$ and every internal node $v$ on the path from the root to $\ell$, the value $f_\ell(y_v)$ equals the label of the edge taken at $v$, where the left edge is labeled $0$, and the right edge is labeled $1$. Such a tree is called complete if all leaves are at the same depth.

The Littlestone Dimension of $\calH$, denoted as $\LDim(\calH)$, is defined as the depth of the deepest complete mistake tree $T$ over $Y$ and $\calH$.
\end{definition}
\begin{lemma}\label{lem:Littlestonedropsonpartition}
Let $\calH\subseteq\{0,1\}^Y$ with $\LDim(\calH)=d$ and fix $y\in Y$ on which two hypotheses in $\calH$ disagree. For $b\in\{0,1\}$, 
\begin{align*}
\calH^{(0)}&=\{f\in\calH:f(y)=0\}\\
\calH^{(1)}&=\{f\in\calH:f(y)=1\}
\end{align*}
Then for some $b\in\{0,1\}$,
\[\LDim(\calH^{(b)})\leq d-1\]
\end{lemma}
\begin{proof}
Suppose both $\calH^{(0)}$ and $\calH^{(1)}$ shatter a complete
binary tree of depth $d$. Form a new tree with root labeled $y$,
and attach the tree shattered by $\calH^{(b)}$ to the edge labeled
$b$, for each $b\in\{0,1\}$.

Consider any root-to-leaf path, and let $b$ be its first edge label.
Some $f\in\calH^{(b)}$ realizes the rest of the path. Since $f(y)=b$,
the same $f$ realizes the entire path. Thus $\calH$ shatters a tree
of depth $d+1$, contradicting $\LDim(\calH)=d$.
\end{proof}

\begin{definition}
For a total function $f\colon\{0,1\}^n\times\{0,1\}^n\to\{0,1\}$, the concept class induced by $f$, denoted as $\calH_f$, is defined as
\[\calH_f=\{f(x,\,\cdot\,)\mid x\in\{0,1\}^n\}\]
For $A\subseteq\{0,1\}^n$, we define $\calH_{f,A}$ as
\[\calH_{f,A}=\{f(x,\,\cdot\,)\mid x\in A\}\]
When $f$ is clear from context, we simply use $\calH_{A}$.
\end{definition}

\subsection{Pseudodeterministic Algorithms}
\begin{definition}[\cite{GG2011,GGR2013}]
An algorithm $\calA$ is $\delta$-pseudodeterministic if for every input $x$ there exists some canonical output $c_x$ such that
\[\Pr(\calA(x)=c_x)\geq1-\delta\]
When we omit $\delta$ and say that $\calA$ is pseudodeterministic, we take $\delta$ to be the failure probability from the correctness guarantee.
\end{definition}


\subsection{Data Streaming Model}
Let $U$ be a universe of size $N$. A stream $\calD$ is a sequence of items from $U$, and an algorithm $\calA$ is given one-way access to the stream $\calD$. The goal is to estimate a desired function of the stream using as little memory and update time as possible, typically polylogarithmic in universe size and stream length $|\calD|$.

\begin{definition}[Frequency Moments]
For a stream $\calD=(a_1,\ldots,a_m)$ and $u\in U$, let $f_u(\calD)$ denote the number of times $u$ appears in $\calD$, i.e.,
\[f_u(\calD)=|\{i\in[m]\mid a_i=u\}|\]
For $p\in\mathbb{N}$, the $p$th frequency moment of $\calD$ is defined as
\[\sfF_p(\calD)=\sum_{u\in U}\left(f_u(\calD)\right)^p\]
where $0^0=0$.
\end{definition}
So $\sfF_0(\calD)$ is the number of unique elements in $\calD$ and $\sfF_1(\calD)$ is the length of the stream.

\begin{definition}
Let $\varepsilon,\delta\in(0,1)$. A streaming algorithm is said to $(\varepsilon,\delta)$-approximate $\sfF_p$ if for all streams $\calD$, it holds that
\[\Pr(|\calA(\calD)-\sfF_p(\calD)|\leq\varepsilon\sfF_p(\calD))\geq1-\delta\]
\end{definition}

\subsection{Communication Complexity}
Let $\psi\colon\{0,1\}^n\times\{0,1\}^n\rightharpoonup\{0,1\}$ be partial function called the communication problem. Alice has $x\in\{0,1\}^n$, and Bob has $y\in\{0,1\}^n$ are promised that $(x,y)\in\dom\psi$. Both are unaware of each other's string but have access to the same shared random bits. We work in the one-way communication model: only Alice may speak to Bob, and at the end Bob must output $\psi(x,y)$. Alice and Bob may agree on a strategy before receiving their inputs, and the cost of the protocol is the length of the longest message sent by Alice over inputs and random bits. We emphasize that Alice and Bob only need to be correct on inputs from $\dom\psi$ to solve $\psi$.

We use $\Rarrow_{\delta}(\psi)$ to denote the randomized one-way communication complexity of $\psi$, i.e., the minimum number of bits Alice needs to send Bob to compute $\psi$ over inputs $\dom\psi$ with error at most $\delta$.
\begin{definition}
A total function $f\colon\{0,1\}^n\times\{0,1\}^n\to\{0,1\}$ is said to complete the partial function $\psi\colon\{0,1\}^n\times\{0,1\}^n\rightharpoonup\{0,1\}$ if for all $(x,y)\in\dom\psi$ it holds that
\[f(x,y)=\psi(x,y)\]
In particular, for $(x,y)\notin\dom\psi$, $f$ must assign either $0$ or $1$ to the input $(x,y)$, which was not assigned an input by $\psi$.
\end{definition}

\begin{definition}
For a communication problem $\psi\colon\{0,1\}^n\times\{0,1\}^n\rightharpoonup\{0,1\}$, we let $\PDarrow_\delta(\psi)$ denote the pseudodeterministic one-way communication complexity of $\psi$, i.e.,
\[\PDarrow_\delta(\psi)=\min\left\{\Rarrow_{\delta}(f):\textup{$f$ completes $\psi$}\right\}\]
\end{definition}
Intuitively, $\PDarrow_\delta(\psi)$ can be thought of as the randomized communication complexity of the ``easiest'' completion $f$ of $\psi$. When $\psi$ is a total function, $\PDarrow_\delta(\psi)=\Rarrow_{\delta}(\psi)$; thus, the study of pseudodeterministic communication complexity is interesting only for strictly partial functions.

The partial function we shall be studying is $\GapHam$ defined as follows
\begin{definition}
Let $\gamma\in(0,\frac{1}{2})$. The communication problem $\GapHam_{n,\gamma}\colon\{0,1\}^n\times\{0,1\}^n\rightharpoonup\{0,1\}$ is the partial function defined as
\[\GapHam_{n,\gamma}=\begin{cases}
1&\textup{if $\dist(x,y)\geq(1-\gamma)n$}\\
0&\textup{if $\dist(x,y)\leq \gamma n$}
\end{cases}\]
\end{definition}
Consider the protocol $\calP$ where Alice and Bob publicly sample $O_{\gamma,\delta}(1)$ indices independently and uniformly, and Alice sends her input at those bits, and Bob outputs the majority of the sampled disagreement bits. This protocol solves $\GapHam$ over the promised inputs, when $\dist(x,y)\geq(1-\gamma)n$ or $\dist(x,y)\leq\gamma n$ and hence $\Rarrow_\delta(\GapHam_{n,\gamma})=O_{\gamma,\delta}(1)$. However, when $\dist(x,y)=\frac{n}{2}$, then this protocol has the property $\Pr(\calP(x,y)=0)=\frac{1}{2}=\Pr(\calP(x,y)=1)$, thus $\calP$ is not pseudodeterministic and isn't solving some completion of $\GapHam_{n,\gamma}$ because it doesn't output a fixed value with probability at least $1-\delta$.

\begin{theorem}[\cite{FX14}]\label{thm:RandomizedCCLittlestoneLowerBound}
For any $\delta\in(0,1/2)$ and communication problem $f\colon\{0,1\}^n\times\{0,1\}^n\to\{0,1\}$ that is a total function
\[\Rarrow_\delta(f)=\Omega_\delta(\LDim(\calH_f))\]
\end{theorem}





\subsection{Deficit}
\begin{definition}
Let $J\subseteq[n]$ be a set of coordinates and $R\subseteq\{0,1\}^n\times\{0,1\}^n$ be a rectangle that agrees on $[n]\setminus J$. The deficit of $R$ in $J$, denoted as $D_J(R)$, is defined as
\[D_J(R)=\log_2\frac{4^{|J|}}{|R|}\]
\end{definition}
Let $R\subseteq\{0,1\}^n\times\{0,1\}^n$ be a rectangle that agrees on $[n]\setminus J$. As an example, we assume $J=[m]$ where $m\leq n$, so in this rectangle only the first $m$ bits are allowed to be different; the remaining $n-m$ bits are fixed. We can therefore view $R$ as a rectangle in $\{0,1\}^m\times\{0,1\}^m$. Its deficit measures the fraction of this space that it occupies: if $D_J(R)=d$, then $|R|/4^m=2^{-d}$.

\subsection{Density}
Fix a function $f\colon\{0,1\}^n\times \{0,1\}^n\to\{0,1\}$.
\begin{definition}
Let rectangle $R=A\times B\subseteq\{0,1\}^n\times \{0,1\}^n$ be a rectangle. The density of $R$ under $f$, denoted as $\Delta(R)$, is defined as 
\[\Delta(R)=\frac{|\{(x,y)\in R:f(x,y)=1\}|}{|R|}\]
The row density of $x\in A$ in $R$ under $f$, denoted as $\Delta_{\row,R}(x)$, is defined as 
\[\Delta_{\row,R}(x)=\frac{|\left\{y\in B:f(x,y)=1\right\}|}{|B|}\]
The column density of $y\in B$ in $R$ under $f$, denoted as $\Delta_{\col,R}(y)$, is defined as 
\[\Delta_{\col,R}(y)=\frac{|\left\{x\in A:f(x,y)=1\right\}|}{|A|}\]
\end{definition}

\begin{definition}
Let $\eta\in[0,\frac{1}{2}]$ and $R=A\times B\subseteq\{0,1\}^n\times\{0,1\}^n$ be a rectangle. A column $y\in B$ is $\eta$-balanced in $R$ if 
\[\eta\leq\Delta_{\col,R}(y)\leq1-\eta\]
otherwise we say the column $y$ is $\eta$-heavy, i.e.,
\[\Delta_{\col,R}(y)<\eta\qquad\textup{or}\qquad\Delta_{\col,R}(y)>1-\eta\]
\end{definition}

%% file: Contributions.tex
\section{Contributions}\label{sec:contributions}
Our main technical contribution is the following theorem.
\begin{theorem}[\Cref{thm:GapHamCompletionLittlestonenLowerBound} Restated]
Let $\gamma\in(0,1/2)$. Every completion $f\colon\{0,1\}^n\times\{0,1\}^n\to\{0,1\}$ of $\GapHam_{n,\gamma}$ satisfies $\LDim(\calH_f)=\Omega_\gamma(n)$.
\end{theorem}
The proof starts with the entire rectangle $\{0,1\}^n\times\{0,1\}^n$ and then repeatedly restricts it so that every surviving row and column agree on an additional coordinate, while preserving a $1$-entry. Littlestone dimension controls the cost of these restrictions: whenever a column splits the current rows into two large classes according to their label, at least one class has smaller Littlestone dimension. If the Littlestone dimension were too small, we could keep restricting the rectangle until every surviving pair $(x,y)$ had distance at most $\gamma n$, while still retaining some pair with $f(x,y)=1$. The Gap Hamming promise rules this out, since it requires $f(x,y)=0$ for every such pair.

Using \Cref{thm:RandomizedCCLittlestoneLowerBound}, we achieve that $\GapHam_{n,\gamma}$ has $\Omega(n)$ pseudodeterministic one-way communication complexity.
\begin{theorem}[\Cref{thm:GapHamPDCCLowerBound} Restated]
For every $\gamma,\delta\in(0,1/2)$
\[\PDarrow_{\delta}(\GapHam_{n,\gamma})=\Omega_{\gamma,\delta}(n)\]
\end{theorem}
Finally, using standard reduction techniques from communication complexity to streaming, we obtain the following space lower bound for pseudodeterministic frequency moment approximation.

\begin{theorem}[\Cref{thm:PDF0apprimxationlowerbound} Restated]
Let $\varepsilon,\delta\in(0,\frac{1}{4}]$. Any pseudodeterministic streaming algorithm that $(\varepsilon,\delta)$-approximates $\sfF_0$ over a universe of size $N$ requires $\Omega(N)$ bits of space.
\end{theorem}

\begin{theorem}[\Cref{thm:PDFKapprimxationlowerbound} Restated]
Fix an integer $k\geq2$ and let $\varepsilon,\delta\in(0,\frac{1}{4}]$. Any pseudodeterministic streaming algorithm that $(\varepsilon,\delta)$-approximates $\sfF_k$ over a universe of size $N$ requires $\Omega(N)$ bits of space.
\end{theorem}

%% file: LowerBound.tex
\section{Main Technical Theorem}\label{sec:littlestone}
In this section, we will be proving the following main technical result.
\begin{theorem}\label{thm:GapHamCompletionLittlestonenLowerBound}
Let $\gamma\in(0,1/2)$. Every completion $f\colon\{0,1\}^n\times\{0,1\}^n\to\{0,1\}$ of $\GapHam_{n,\gamma}$ satisfies $\LDim(\calH_f)=\Omega_\gamma(n)$.
\end{theorem}
Before giving the full proof, we first prove two technical lemmas and provide an overview of the proof.

\input{DensityBoosting}

\input{BitFixing}
\subsection{Proof Overview}
For simplicity, we consider a completion $f\colon\{0,1\}^n\times\{0,1\}^n\to\{0,1\}$ of $\GapHam_{n,\gamma}$ with $\gamma=\frac{1}{4}$, 
\begin{enumerate}
\item If $\dist(x,y)\geq\frac{3n}{4}$ then $f(x,y)=1$
\item If $\dist(x,y)\leq\frac{n}{4}$ then $f(x,y)=0$
\item If $\frac{n}{4}<\dist(x,y)<\frac{3n}{4}$ then $f(x,y)$ can be either $0$ or $1$.
\end{enumerate}

Let $J\subseteq[n]$ be the set of active coordinates of size $m:=|J|$ and $I:=[n]\setminus J$ be the set of inactive coordinates. Let $R\subseteq\{0,1\}^n\times\{0,1\}^n$ be a rectangle that agrees $I$. This means if $(x,y)\in R$ with $x=x_1\ldots x_n$ and $y=y_1\ldots y_n$ satisfies $\forall i\in I\ldotp x_i=y_i$, i.e., strings $x$ and $y$ agree on the indices in $I$. This restricts the rectangle to only have pairs of strings that disagree on the coordinate set $J$; therefore, $\dist(x,y)\leq |J|=m$. Now further assume that $\Delta(R)\geq\frac{1}{2}$, or even the extreme case that there exists some $(x^*,y^*)\in R$ such that $f(x^*,y^*)=1$, this forces $\frac{n}{4}<\dist(x^*,y^*)\leq m$, i.e., more than $n/4$ coordinates must remain active.

We start with the full rectangle $R_0=\{0,1\}^n\times\{0,1\}^n$, with all coordinates active. By symmetry, we may assume $\Delta(R_0)\geq 1/2$, replacing $f$ by $1-f(x,\bar y)$ if necessary. This transformation preserves both the Gap Hamming promise and Littlestone dimension.

We construct nested rectangles $R_0\supseteq R_1\supseteq\cdots\supseteq R_K$. In round $k$, let $J_k$ be the set of active coordinates of size $m_k$, we first boost the density of $R_k$ to obtain $R_k'$. If its deficit exceeds $m_k/2$, we stop. Otherwise, the Bit Fixing Lemma lets us fix one active coordinate to a common bit. Every pair in the resulting rectangle $R_{k+1}$ agrees on this coordinate, so the number of active coordinates decreases by $1$. The boost ensures that $\Delta(R_{k+1})\geq 1/2$, so a $1$-entry survives.

Each completed round removes one active coordinate, while a single $1$-entry forces more than $n/4$ coordinates to remain active. Thus we eventually reach a round $K$ in which the boosted rectangle satisfies 
\[D_{J_K}(R_K')>\frac{m_K}{2}>\frac{n}{8}\]
Suppose for contradiction that $\LDim(\calH_f)=o(n)$. The dimension drops over all rounds sum to $o(n)$. Each boost that makes a dimension-reducing cut increases the deficit by at most a constant times its dimension drop, so these boosts contribute only $o(n)$, even after the constant-factor amplification from bit fixing. By choosing $\eta$ sufficiently small, the remaining boosts contribute at most $n/16$ in total for all sufficiently large $n$. The final deficit is therefore at most $n/16+o(n)$, contradicting the lower bound $D_{J_K}(R_K')>n/8$.

\subsection{The Proof}
Let $L=\LDim(\calH_f)$. We start with the full rectangle $R_0:=A_0\times B_0=\{0,1\}^n\times\{0,1\}^n$, $L_0:=\LDim(\calH_{A_0})=L$, the set of free coordinates $J_0:=[n]$ of size $m_0:=n$, the set of inactive coordinates $I_0=\emptyset$ and the deficit $D_0:=D_{J_0}(R_0)=0$. We assume $\Delta(R_0)\geq 1/2$, replacing $f$ by $1-f(x,\bar y)$ if necessary. We will repeatedly shrink $R_0\supseteq R_1\supseteq\ldots\supseteq R_K$ and at round $k$ we always let
\begin{align*}
R_k&=A_k\times B_k\\
L_k&=\LDim(\calH_{A_k})\\
J_k&=\textup{set of free coordinates}\\
I_k&=[n]\setminus J_k=\textup{set of inactive coordinates}\\
m_k&=|J_k|\\
D_k&=D_{J_k}(R_k)
\end{align*}
We always maintain the following invariants
\begin{enumerate}
\item $\Delta(R_k)\geq\frac{1}{2}$
\item $|I_k|=k$, i.e., each round we fix one bit.
\item $R_k$ agrees on $I_k$, and therefore, $\forall (x,y)\in R_k\ldotp \dist(x,y)\leq m_k=n-k$
\end{enumerate}
Let $\eta:=\frac{\gamma^3}{128}$ denoting the boosting parameter. 

\paragraph{Round $k$.} Assume all parameters associated with round $k$ have been defined. 
\begin{enumerate}
\item Boost the density of $R_k$ using \nameref{lem:densityboosting} to at least $1-\eta$ to get $R_k'=A_k'\times B_k'$ with $L'_k:=\LDim(\calH_{A'_k})$ and an integer $T_k$ counting the balanced-column splits during the boost. We now have $\Delta(R_k')\geq1-\eta$ and $L_k'\leq L_k-T_k$.
\item If $D_{J_k}(R_k')\leq\frac{m_k}{2}$ then apply the \nameref{lem:bitfixinglemma} to fix some bit $b_k\in\{0,1\}$ at some position $i_k\in J_k$ on $R_{k}'$; we define $R_{k+1}:=A_{k+1}\times B_{k+1}$ to be the resultant $(i_k,b_k)$-restriction of the rectangle $R_k'$. We now have that $R_{k+1}$ agrees on an additional index, i.e., $R_{k+1}$ agrees on  $I_{k+1}:=I_{k}\cup\{i_k\}$ and the new set of active coordinates is $J_{k+1}:=J_{k}\setminus\{i_k\}$ of size $m_{k+1}:=m_k-1$.

Otherwise if $D_{J_k}(R_k')>\frac{m_k}{2}$ then we stop at $K=k$.
\end{enumerate} 

\paragraph{Invariants.} The boosted rectangle contains at most $\eta|R'_k|$ zeros. By \Cref{lem:bitfixinglemma}, we have $|R_{k+1}|\geq\frac{|R_k'|}{8}$. Even if every zero survives this fix, the ratio of 0s to the size of the rectangle is at most $\frac{\eta|R'_k|}{|R_{k+1}|}\leq 8\eta$. Thus the density is bounded by
\[\Delta(R_{k+1})\geq1-8\eta\geq\frac{3}{4}\]
The other two invariants follow from the choice of the restriction. Initially $I_0=\varnothing$. In each completed round, we choose $i_k\in J_k=[n]\setminus I_k$ and set $I_{k+1}=I_k\cup\{i_k\}$. Thus each round adds exactly one new inactive coordinate, so $|I_k|=k$.

Agreement on $I_0$ holds trivially. If $R_k$ agrees on $I_k$, then every pair $(x,y)\in R_{k+1}\subseteq R_k$ still agrees on $I_k$. Moreover, the $(i_k,b_k)$-restriction ensures that $x_{i_k}=y_{i_k}$. Hence $R_{k+1}$ agrees on all of $I_{k+1}$.

\paragraph{Termination.}
Suppose for contradiction, iteration reaches round $k\geq(1-\gamma)n$, the hamming distance of any $(x,y)\in R_k$ satisfies $\dist(x,y)\leq m_k=n-k\leq\gamma n$, but $\Delta(R_k)\geq\frac{1}{2}$, i.e., there exists some string $(x^*,y^*)\in R_k$, such that $f(x^*,y^*)=1$, which means that $\dist(x^*,y^*)>\gamma n$. This is a contradiction; therefore, there must exist some terminating round $K<(1-\gamma)n$ for which the stopping criteria 
\begin{equation}
D_{J_K}(R_K')>\frac{m_K}{2}\label{eqn:stoppingconditionbound}
\end{equation}
and because $K<(1-\gamma)n$ the number of free coordinates is
\begin{equation}
m_K=n-K>\gamma n\label{eqn:freecoordinateslowerbound}
\end{equation}

\paragraph{Upper bound on the deficit.}
Each boost adds to the deficit, and only the subsequent bit fixes can amplify that increase. Since every amplification factor is at least one, multiplying the sum of all boost increases by the product of all bit-fixing factors gives a worst-case upper bound.

We bound the total increase from boosting. If $T_k\geq1$, then
\[
D_{J_k}(R'_k)-D_k
\leq 5+T_k\log_2(1/\eta)
\leq (5+\log_2(1/\eta))T_k.
\]
If $T_0=0$, \nameref{lem:densityboosting} bounds the initial deficit increase by $5$. For $k\geq1$ with $T_k=0$, the preceding bit fix gives $1-\Delta(R_k)\leq8\eta$. In this case, the boost only discards low-density rows and then low-density columns. At least half of the discarded entries are zeros, so at most $16\eta|R_k|$ entries are discarded. Hence
\[
D_{J_k}(R'_k)-D_k
=\log_2\frac{|R_k|}{|R'_k|}
\leq-\log_2(1-16\eta)
\leq32\eta.
\]

Since the row classes are nested, monotonicity of Littlestone dimension gives \(\sum_{k=0}^{K}T_k\leq L\). Using this, we obtain
\begin{align*}
\sum_{k=0}^{K}\left(D_{J_k}(R'_k)-D_k\right)
&\leq 5+32\eta K
   +(5+\log_2(1/\eta))\sum_{k=0}^{K}T_k\\
&\leq 5+32\eta K+(5+\log_2(1/\eta))L\\
&\leq 5+\frac{\gamma^3n}{4}+(5+\log_2(1/\eta))L
\end{align*}
The last inequality uses $\eta=\frac{\gamma^3}{128}$ and $K<(1-\gamma)n\leq n$.

A bit fix with $\ell$ free coordinates multiplies the deficit by at most $1+2/\ell$. Since each fix removes one free coordinate, the total amplification is at most
\begin{align*}
\prod_{\ell=m_K+1}^{n}\left(1+\frac{2}{\ell}\right)&\leq\prod_{\ell=m_K+1}^{n}\left(\frac{\ell+1}{\ell}\right)^2\\
&=\left(\frac{n+1}{m_K+1}\right)^2\\
&\leq\left(\frac{n}{m_K}\right)^2\\
&<\frac{1}{\gamma^2}
\end{align*}
where the last inequality uses $m_K=n-K$ and $K<(1-\gamma)n$ from our stopping condition. Since $D_0=0$, in the worst case the deficit can be at most
\begin{align*}
D_{J_K}(R'_K)&\leq \underbrace{\prod_{\ell=m_K+1}^{n}\left(1+\frac{2}{\ell}\right)}_{\textup{Bit Fixing}}\cdot \underbrace{\sum_{k=0}^{K}\left(D_{J_k}(R'_k)-D_k\right)}_{\textup{Density Boosting}}\\
&\leq \frac{1}{\gamma^2}\left(5+\frac{\gamma^3n}{4}+(5+\log_2(1/\eta))L\right)
\end{align*}

\paragraph{The Lower Bound.}
Combining the amplification bound with \Cref{eqn:stoppingconditionbound,eqn:freecoordinateslowerbound} yields $D_{J_K}(R_{K}')>\frac{\gamma n}{2}$, relating this with the upper bound on deficit and simplifying yields
\[\frac{\gamma^3 n}{2}< 5+\frac{\gamma^3n}{4}+\left(5+\log_2\frac{1}{\eta}\right)L\]
Rearranging yields
\[\LDim(\calH_f)>\frac{\gamma^3 n/4-5}{5+\log_2(1/\eta)}=\Omega_\gamma(n)\]
This completes the proof.

%% file: DensityBoosting.tex
\subsection{Density Boosting}
Fix any function $f\colon\{0,1\}^n\times \{0,1\}^n\to\{0,1\}$. We show how we can boost the density of a rectangle from $\frac{1}{2}$ to $1-\eta$ while maintaining a reasonably large fraction of the rectangle and not increasing the deficit by a large amount. We do so with the help of Littlestone dimension.
\begin{lemma}[Density Boosting Lemma]\label{lem:densityboosting}
Let $R=A\times B\subseteq\{0,1\}^n\times \{0,1\}^n$ be a rectangle. If $\Delta(R)\geq\frac{1}{2}$ then for every $\eta\in(0,\frac{1}{8}]$ there exists a sub-rectangle $R'=A'\times B'\subseteq R$ and an integer $T$ such that
\begin{enumerate}
\item $\Delta(R')\geq1-\eta$
\item $|R'|\geq\frac{\eta^T}{24}|R|$
\item $\LDim(\calH_{A'})\leq \LDim(\calH_A)-T$
\item For every fixed $J\subseteq[n]$ such that $R$ agrees on $[n]\setminus J$ the increase in deficit is bounded by
    \[D_J(R')\leq D_J(R)+5+T\log_2(1/\eta)\]
\end{enumerate}
\end{lemma}
\begin{proof}
Define $A_0\subseteq A$ as 
\[A_0=\left\{x\in A: \Delta_{\row,R}(x)\geq\frac{1}{4}\right\}\]
Because of an averaging argument if $p=\frac{|A_0|}{|A|}$ then
\[\frac{1}{2}\leq \Delta(R)\leq p\cdot 1+(1-p)\cdot\frac{1}{4}\]
Solving yields $p\geq\frac{1}{3}$, in other words $|A_0|\geq \frac{1}{3}|A|$. So we retain a constant fraction of rows. We repeatedly shrink $A_0$ by constructing $A_0\supseteq A_1\supseteq\ldots \supseteq A_T$.

\paragraph{Stage $t$.} Suppose we are in stage $t$ and $A_t$ is defined; we always let $L_t=\LDim(\calH_{A_t})$. 
\begin{description}[labelindent=1cm]
\item[Case 1.] If every column in $A_t\times B$ is $\eta$-heavy, then we stop with $T=t$.
\item[Case 2.] Otherwise some column $y^*\in B$ is $\eta$-balanced, We partition $A_t=A_t^{(0)}\sqcup A_t^{(1)}$ according to the value of $f(x,y^*)$:
\begin{align*}
A_t^{(0)}&=\left\{x\in A_t:f(x,y^*)=0\right\}\\
A_t^{(1)}&=\left\{x\in A_t:f(x,y^*)=1\right\}
\end{align*}
In particular, we have that $\LDim(\calH_{A_t^{(0)}})\leq L_t-1$ or $\LDim(\calH_{A_t^{(1)}})\leq L_t-1$ by \Cref{lem:Littlestonedropsonpartition}. Let $b\in\{0,1\}$ be such that $\LDim(\calH_{A_t^{(b)}})\leq L_t-1$ and we define $A_{t+1}:=A_t^{(b)}$, i.e., $A_{t+1}$ is the set that reduces the Littlestone dimension by at least $1$. Thus we have $L_{t+1}:=\LDim(\calH_{A_t^{(b)}})\leq L_t-1$. Since we are splitting an $\eta$-balanced column, both parts contain at least $\eta|A_t|$ rows, i.e., $|A_{t+1}|\geq\eta \cdot|A_t|$.
\end{description}

After $T$ rounds, we are left with a rectangle $R_T:=A_T\times B$ such that every column in $R_T$ is $\eta$-heavy. We select only those columns whose column density is at least $1-\eta$, i.e., define $B'\subseteq B$
\[B'=\left\{y\in B : \Delta_{\col,R_T}(y)\geq1-\eta\right\}\]

Since $A_T\subseteq A_0$, we have that the row density of any $x\in A_T$ still satisfies $\Delta_{\row,R_T}(x)=\Delta_{\row,R}(x)\geq\frac{1}{4}$ by construction and therefore the density of the rectangle $R_T$ satisfies $\Delta(R_T)\geq\frac{1}{4}$. Let $q=\frac{|B'|}{|B|}$, by an averaging argument we have
\[\frac{1}{4}\leq\Delta(R_T)\leq q+(1-q)\eta\leq q+\eta\]
Since $\eta\leq\frac{1}{8}$, it follows that $q\geq\frac{1}{8}$, in other words, $|B'|\geq \frac{1}{8}|B|$.

Define $A'=A_T$ and the rectangle $R'=A'\times B'$. As $B'$ consists only of columns with density at least $1-\eta$, the entire rectangle $R'$ has density
\[\Delta(R')\geq1-\eta\]
By construction, at each stage we decreased the Littlestone Dimension by at least $1$, since we do this $T$ times, the Littlestone Dimension of $\calH_{A_T}$ drops by at least $T$ from the Littlestone Dimension of the initial $\calH_{A_0}$, so $L_T\leq L_0-T$. The first restriction from $A\supseteq A_0$ might not have dropped the Littlestone dimension, so by monotonicity of the Littlestone dimension we have $L_0\leq \LDim(\calH_A)$. The final Littlestone dimension must have dropped by at least $T$.
\[\LDim(\calH_{A'})=L_T\leq L_0-T\leq \LDim(\calH_A)-T\]

Solving the recurrence $|A_{t+1}|\geq\eta \cdot|A_t|$ we have $|A'|=|A_T|\geq\eta^T|A_0|\geq\frac{\eta^T}{3}|A|$. Thus the size of $R'$ bounded below by
\[|R'|=|A'|\cdot|B'|\geq\frac{\eta^T}{3}|A|\cdot \frac{1}{8}|B|=\frac{\eta^T}{24}|R|\]
We now prove the bound on the increase in deficit
\begin{align*}
D_J(R')-D_J(R)
&=\log_2\frac{4^{|J|}}{|R'|}-\log_2\frac{4^{|J|}}{|R|} \\
&=\log_2\frac{|R|}{|R'|} \\
&\leq\log_2 24+T\log_2(1/\eta) \\
&\leq 5+T\log_2(1/\eta)\tag*{\qedhere}
\end{align*}
\end{proof}

%% file: BitFixing.tex
\subsection{Bit Fixing}
We show how to fix a common bit on one active coordinate while retaining a large fraction of $R$ and controlling the increase in deficit. In particular, if the deficit is at most $m/2$, we can fix one more coordinate while retaining at least one eighth of the rectangle.

\begin{lemma}[Bit Fixing Lemma]\label{lem:bitfixinglemma}
Let $R=A\times B\subseteq\{0,1\}^n\times\{0,1\}^n$ be a rectangle. Let $J\subseteq[n]$ be the set of active coordinates, with $m=|J|\geq1$, and let $I=[n]\setminus J$ be the set of inactive coordinates. If $R$ agrees on $I$ then there exists a coordinate $i\in J$ and $b\in\{0,1\}$ such that
\begin{enumerate}
\item $|R_{i,b}|\geq \frac14\left(1-\frac{D_J(R)}{m}\right)|R|$
\item $R_{i,b}$ agrees on $I\cup\{i\}$
\end{enumerate}
If $D_J(R)\leq m/2$, then the same restriction satisfies
\[|R_{i,b}|\geq\frac{|R|}{8}\qquad\textup{and}\qquad D_{J\setminus\{i\}}(R_{i,b})\leq\left(1+\frac2m\right)D_J(R)\]
\end{lemma}
\begin{proof}
Abbreviate $D=D_J(R)$. Without loss of generality, assume $|A|\geq|B|$, so $|A|^2\geq|R|$. Let $X\sim\Unif(A)$ and $Y\sim\Unif(B)$ be independent, so that $(X,Y)$ is uniform on $R$. We use $H(X)$ to denote the shannon entropy of $X$ and for $p\in[0,1]$ we let $H(p)=H(\Bern(p))$.

\paragraph{Choosing $i$.}
Since the coordinates outside $J$ are fixed, $X$ is determined by bits indexed by $J$. By subadditivity of entropy,
\[\log_2|A|=H(X)\leq\sum_{j\in J}H(X_j)\]
Thus some $i\in J$ satisfies $H(X_i)\geq \log_2|A|/m$. Let $p=\Pr(X_i=1)$. By our choice of $i$ and $|A|^2\geq|R|$,
\[H(p)=H(X_i)\geq\frac{\log_2|A|}{m}\geq\frac{\log_2|R|}{2m}=1-\frac{D}{2m}\]
The entropy bound $2(p-\frac{1}{2})^2\leq1-H(p)$ now gives
\[\left(p-\frac{1}{2}\right)^2\leq\frac{D}{4m}\]

\paragraph{Choosing $b$.}
Let $q=\Pr(Y_i=1)$. By independence, fixing both bits to $0$
retains a fraction $(1-p)(1-q)$ of $R$, and fixing both bits
to $1$ retains a fraction $pq$. In particular,
\[
\frac{|R_{i,0}|+|R_{i,1}|}{|R|}
=\Pr(X_i=Y_i)=(1-p)(1-q)+pq.
\]
Choose $b$ giving the larger of $R_{i,0}$ and $R_{i,1}$.
If $q\geq1-p$, then $pq\geq p(1-p)$. Otherwise, $1-q>p$,
so $(1-p)(1-q)\geq p(1-p)$. Therefore,
\[\frac{|R_{i,b}|}{|R|}
\geq p(1-p)
=\frac14-\left(p-\frac{1}{2}\right)^2
\geq\frac14\left(1-\frac{D}{m}\right)\]
Moreover, every pair in $R_{i,b}\subseteq R$ still agrees on $I$,
and the restriction ensures $x_i=y_i=b$. Thus $R_{i,b}$ agrees
on $I\cup\{i\}$.

\paragraph{Deficit after fixing $i$.}
Suppose $D\leq m/2$. The size bound gives $|R_{i,b}|\geq |R|/8$.
Since $m-1$ coordinates remain active,
\begin{align*}
D_{J\setminus\{i\}}(R_{i,b})-D
&=\log_2\frac{|R|}{4|R_{i,b}|}\\
&\leq-\log_2\left(1-\frac{D}{m}\right)
\leq\frac{2D}{m}
\end{align*}
The last inequality uses $\log_2(1-t)\geq-2t$ on $[0,1/2]$,
by concavity. Hence
\[D_{J\setminus\{i\}}(R_{i,b})\leq\left(1+\frac2m\right)D\qedhere\]
\end{proof}

%% file: ApplicationsOfLowerBound.tex
\section{Applications of Lower Bound in Pseudodeterminism}\label{sec:pseudodeterminism}
In this section, we prove consequences of the Littlestone dimension lower bound for completions of $\GapHam_{n,\gamma}$. Firstly, we show that pseudodeterministic one-way communication complexity of $\GapHam_{n,\gamma}$ must be $\Omega(n)$, and then we show a linear space lower bound for pseudodeterministic approximation of frequency moments.
\subsection{Pseudodeterministic One-Way Communication Complexity}
\begin{theorem}\label{thm:GapHamPDCCLowerBound}
For every $\gamma,\delta\in(0,1/2)$
\[\PDarrow_{\delta}(\GapHam_{n,\gamma})=\Omega_{\gamma,\delta}(n)\]
\end{theorem}
\begin{proof}
Let $f\colon\{0,1\}^n\times\{0,1\}^n\to\{0,1\}$ be a completion of $\GapHam_{n,\gamma}$. By \Cref{thm:GapHamCompletionLittlestonenLowerBound}, we have that $\LDim(\calH_f)=\Omega_\gamma(n)$; this is a lower bound on randomized one-way communication complexity by \Cref{thm:RandomizedCCLittlestoneLowerBound}
\[\Rarrow_\delta(f)=\Omega_{\gamma,\delta}(\LDim(\calH_f))=\Omega_{\gamma,\delta}(n)\]
Every completion has $\Omega_{\gamma,\delta}(n)$ randomized complexity. Taking the minimum over all completions $f$ gives
\[\PDarrow_\delta(\GapHam_{n,\gamma})=\Omega_{\gamma,\delta}(n)\qedhere\]
\end{proof}

\subsection{Pseudodeterministic Streaming Algorithms}
\begin{theorem}\label{thm:PDF0apprimxationlowerbound}
Let $\varepsilon,\delta\in(0,\frac{1}{4}]$. Any pseudodeterministic streaming algorithm that $(\varepsilon,\delta)$-approximates $\sfF_0$ over a universe of size $N$ requires $\Omega(N)$ bits of space.
\end{theorem}
\begin{proof}
Let $\calA$ be a pseudodeterministic streaming algorithm that $(\varepsilon,\delta)$-approximates $\sfF_0$ over a universe of size $N$ using space $s$. Let $n=\lfloor N/2\rfloor$ and $\gamma=\frac{1}{10}$. We reduce from the pseudodeterministic one-way communication complexity of $\GapHam_{n,\frac{1}{10}}$.

Consider the following protocol $\calP$ for $\GapHam_{n,\frac{1}{10}}$
\begin{enumerate}
\item Alice receives $x=x_1\ldots x_n\in\{0,1\}^n$ and Bob receives
      $y=y_1\ldots y_n\in\{0,1\}^n$.
\item Alice streams $\calD_x:=((1,x_1),\ldots,(n,x_n))$ into $\calA$ and sends the state to Bob using at most $s$ bits of communication.
\item Bob continues streaming $\calD_y:=((1,y_1),\ldots,(n,y_n))$ into $\calA$ and at the end has $\calA(\calD_x\calD_y)$.
\item Bob outputs $1$ if $\calA(\calD_x\calD_y)\geq7n/5$; otherwise Bob outputs $0$.
\end{enumerate}

The items belong to $[n]\times\{0,1\}$, a universe of size $2n\leq N$, which we identify with a subset of the streaming universe. Let $\calD_{x,y}:=\calD_x\calD_y$. At coordinate $i$, the stream contains one distinct item if $x_i=y_i$ and two if $x_i\neq y_i$. Hence
\[\sfF_0(\calD_{x,y})=n+\dist(x,y)\]

For each stream $\calD$, let $c_{\calD}\in\mathbb{R}$ denote the canonical value of $\calA$ on $\calD$, so that
\[\Pr(\calA(\calD)=c_{\calD})\geq\frac{3}{4}\]
The value $c_{\calD}$ must be an accurate estimate of $\sfF_0(\calD)$. Otherwise, $\calA$ would fail with probability at least $3/4$, contradicting $\delta\leq1/4$. Define $f\colon\{0,1\}^n\times\{0,1\}^n\to\{0,1\}$ by
\[f(x,y)=\begin{cases}
1 & \textup{if $c_{\calD_{x,y}}\geq 7n/5$} \\
0 & \textup{otherwise}
\end{cases}\]
Since $\sfF_0(\calD_{x,y})=n+\dist(x,y)$ and $\varepsilon\leq1/4$, the two promised cases follow.
\begin{enumerate}
\item If $\dist(x,y)\leq\frac{n}{10}$, then
\[c_{\calD_{x,y}}\leq\left(1+\frac{1}{4}\right)\cdot\frac{11n}{10}=\frac{55n}{40}<\frac{7n}{5}
\]
so $f(x,y)=0$.
\item If $\dist(x,y)\geq\frac{9n}{10}$, then
\[c_{\calD_{x,y}}\geq\left(1-\frac{1}{4}\right)\cdot\frac{19n}{10}=\frac{57n}{40}>\frac{7n}{5}\]
so $f(x,y)=1$.
\end{enumerate}
Thus $f$ is a total completion of $\GapHam_{n,\frac{1}{10}}$. On every input pair $(x,y)$, including pairs in the gap, $\calP$ outputs $f(x,y)$ whenever $\calA$ outputs $c_{\calD_{x,y}}$. This occurs with probability at least $3/4$. By \Cref{thm:GapHamPDCCLowerBound},
\[s\geq \PDarrow(\GapHam_{n,\frac{1}{10}})=\Omega(n)=\Omega(N)\qedhere\]
\end{proof}

\begin{theorem}\label{thm:PDFKapprimxationlowerbound}
Fix an integer $k\geq2$ and let $\varepsilon,\delta\in(0,\frac{1}{4}]$. Any pseudodeterministic streaming algorithm that $(\varepsilon,\delta)$-approximates $\sfF_k$ over a universe of size $N$ requires $\Omega(N)$ bits of space.
\end{theorem}
\begin{proof}
Let $\calA$ be a pseudodeterministic streaming algorithm that $(\varepsilon,\delta)$-approximates $\sfF_k$ over a universe of size $N$ using space $s$. Let $n=\lfloor N/2\rfloor$ and $\gamma=1/15$. We reduce from the pseudodeterministic one-way communication complexity of $\GapHam_{n,\gamma}$.

Set $\tau_k=\frac{2}{3}\cdot 2^k n$. Consider the following protocol
$\calP$ for $\GapHam_{n,\gamma}$.
\begin{enumerate}
\item Alice receives $x=x_1\ldots x_n\in\{0,1\}^n$ and Bob receives
      $y=y_1\ldots y_n\in\{0,1\}^n$.
\item Alice streams $\calD_x:=((1,x_1),\ldots,(n,x_n))$ into $\calA$
      and sends the state to Bob using at most $s$ bits of communication.
\item Bob continues streaming $\calD_y:=((1,y_1),\ldots,(n,y_n))$
      into $\calA$ and obtains $\calA(\calD_x\calD_y)$.
\item Bob outputs $1$ if $\calA(\calD_x\calD_y)\leq\tau_k$ and
      outputs $0$ otherwise.
\end{enumerate}

The items belong to $[n]\times\{0,1\}$, a universe of size $2n\leq N$, which we identify with a subset of the streaming universe.
Let $\calD_{x,y}:=\calD_x\calD_y$ and write $d=\dist(x,y)$. At coordinate $i$, if $x_i=y_i$, then one item appears twice and
contributes $2^k$ to the moment. If $x_i\neq y_i$, then two distinct items appear once each and contribute $2$ to the moment. Hence
\[\sfF_k(\calD_{x,y})=2^k(n-d)+2d\]
Since $k\geq2$, we have $2^{1-k}\leq1/2$, so
\[n-d\leq\frac{\sfF_k(\calD_{x,y})}{2^k}=n-d+2^{1-k}d\leq n-\frac{d}{2}\]

For each stream $\calD$, let $c_{\calD}\in\mathbb{R}$ denote the
canonical value of $\calA$ on $\calD$, so that
\[\Pr(\calA(\calD)=c_{\calD})\geq\frac{3}{4}\]
The value $c_{\calD}$ must be an accurate estimate of $\sfF_k(\calD)$.
Otherwise, $\calA$ would fail with probability at least $3/4$,
contradicting $\delta\leq1/4$. Define
$f\colon\{0,1\}^n\times\{0,1\}^n\to\{0,1\}$ by
\[
f(x,y)=
\begin{cases}
1 & \textup{if $c_{\calD_{x,y}}\leq\tau_k$}\\
0 & \textup{otherwise}
\end{cases}
\]
Since $\varepsilon\leq1/4$, the two promised cases follow.
\begin{enumerate}
\item If $\dist(x,y)\leq n/15$, then
\[c_{\calD_{x,y}}\geq \left(1-\frac{1}{4}\right)\cdot 2^k\cdot\frac{14n}{15}=\frac{7}{10}\cdot 2^k n>\tau_k\]
so $f(x,y)=0$.
\item If $\dist(x,y)\geq14n/15$, then
\[c_{\calD_{x,y}}\leq\left(1+\frac{1}{4}\right)\cdot 2^k\cdot\frac{8n}{15}=\frac{2}{3}\cdot 2^k n=\tau_k\]
so $f(x,y)=1$.
\end{enumerate}
Thus $f$ is a total completion of $\GapHam_{n,1/15}$. On every input
pair $(x,y)$, including pairs in the gap, $\calP$ outputs $f(x,y)$
whenever $\calA$ outputs $c_{\calD_{x,y}}$. This occurs with probability
at least $3/4$. By \Cref{thm:GapHamPDCCLowerBound},
\[
s\geq\PDarrow(\GapHam_{n,1/15})=\Omega(n)=\Omega(N).
\qedhere
\]
\end{proof}

%% file: Conclusion.tex
\section{Conclusion}\label{sec:conclusions}
Our main result establishes an $\Omega_{\gamma}(n)$ lower bound on the Littlestone dimension on any completion of $\GapHam_{n,\gamma}$. This implies a lower bound of $\Omega_{\gamma,\delta}(n)$ for the pseudodeterministic one-way communication complexity of $\GapHam_{n,\gamma}$. Reducing $\GapHam$ to streaming, we obtain a linear space lower bound for approximating frequency moments. For every fixed integer $p=0$ or $p\geq2$ and every $\varepsilon,\delta\in(0,1/4]$, any one-pass pseudodeterministic streaming algorithm that $(\varepsilon,\delta)$-approximates $\sfF_p$ over a universe of size $n$ requires $\Omega(n)$ bits of space.

\paragraph{Open Problems.} An $\Omega(n)$ two-way pseudodeterministic communication complexity lower bound of $\GapHam$ still remains open. Such a lower bound would imply an $\Omega(\frac{n}{t})$ space lower bound for a $t$-pass pseudodeterministic streaming algorithms that approximate frequency moments.

%% file: ai.tex
\section{Use of generative AI}\label{sec:ai-statement}

We used OpenAI Codex with Astra 6.2 to help derive the lower bounds. However, we have changed and simplified the proof significantly.  We also used Codex to check the statements of prior results, draft and revise the introduction and related work, and prepare the bibliography. We take responsibility for the mathematical claims, proofs, and exposition.